\documentclass[aps,pra,reprint,superscriptaddress,amsmath,amssymb,longbibliography]{revtex4-2}
\usepackage{amsmath,amssymb}
\usepackage{graphicx}
\usepackage{xcolor}
\usepackage{microtype}
\usepackage[unicode,colorlinks=true,%
linkcolor=blue!45!black,%
citecolor=blue!45!black,urlcolor=blue!45!black]{hyperref}
\hypersetup{
  pdftitle={Failure and instability of generalized Jordan representations for compatible quantum channels},
  pdfauthor={Kunlin Gan, Sui Lin, Fei Shi, Bang-Hai Wang}}
\newtheorem{theorem}{Theorem}
\newtheorem{proposition}{Proposition}
\makeatletter
\renewcommand{\@begintheorem}[2]{%
  \trivlist\setlength{\itemindent}{\parindent}%
  \item[]\leavevmode\phantomsection\normalfont\textit{#1 #2.}\ }
\renewcommand{\@opargbegintheorem}[3]{%
  \trivlist\setlength{\itemindent}{\parindent}%
  \item[]\leavevmode\phantomsection\normalfont\textit{#1 #2 (#3).}\ }
\makeatother
\allowdisplaybreaks[2]
\begin{document}
\title{Failure and instability of generalized Jordan representations
for~compatible~quantum~channels}
\author{Kunlin Gan}
\affiliation{School of Computer Science and Technology, Guangdong University of Technology, Guangzhou 510006, China}
\author{Sui Lin}
\email[]{linsui@gdut.edu.cn}
\affiliation{School of Computer Science and Technology, Guangdong University of Technology, Guangzhou 510006, China}
\author{Fei Shi}
\email[]{shif26@mail.sysu.edu.cn}
\affiliation{Institute of Quantum Computing and Software, School of Computer Science and Engineering,
Sun Yat-sen University, Guangzhou 510006, China}
\author{Bang-Hai Wang}
\email[]{bhwang@gdut.edu.cn}
\affiliation{School of Computer Science and Technology, Guangdong University of Technology, Guangzhou 510006, China}


\begin{abstract}
We exhibit two compatible qubit channels for which no
joint channel admits a generalized Jordan representation.
This gives a counterexample in the smallest possible
dimension to the conjecture of Girard, Pl\'avala, and
Sikora [Nat. Commun. \textbf{12}, 2129 (2021)] that every
compatible pair of channels on a common matrix space
admits a joint channel that is a generalized Jordan
product of its marginals. For a pair of Pauli channels depending on a parameter
$a$ we determine both thresholds exactly. Compatibility persists
up to $a_{\mathrm C}\simeq0.47624$, whereas generalized Jordan
compatibility holds only up to $a_{\mathrm J}=\sqrt2-1$.
A single witness excludes every representable joint channel
throughout $a_{\mathrm J}<a\leq a_{\mathrm C}$.
In arbitrary finite dimensions we characterize the representable
joint channels in terms of the linear images of their marginals.
In particular, every joint channel is representable if both
marginals are surjective. At $a=9/20$
we replace the zero Bloch multiplier of each
Pauli channel by $\epsilon>0$. As $\epsilon\downarrow0$,
we can choose joint Choi matrices that converge to a
positive definite limit. Yet the minimum trace norm over all
auxiliary operators representing joint channels diverges
as $(2\sqrt2-22/9)/\epsilon+O(1)$.
\end{abstract}
\maketitle

\section{Introduction}

Consider a quantum channel with two outputs. Suppose that for
every input state we know the statistics of all measurements
on either output alone. These statistics completely determine
both marginal channels but do not, in general, uniquely
determine the correlations between the outputs.

Two channels with the same input are called compatible
if they are the marginals of a single channel, called a
joint channel for them~\cite{r1,r2}. For classical outputs
this amounts to joint measurability of the corresponding
observables~\cite{r2,r3,r36}. Compatibility is related to
broadcasting~\cite{r32} and measurement
disturbance~\cite{r35,r34,r39}. It is preserved under
postprocessing~\cite{r2}, and incompatibility can be
witnessed in state discrimination tasks~\cite{r37,r38}.

Whether a joint channel exists is a special case of the
quantum channel marginal problem~\cite{r14,r33}. There may be
several joint channels. Which of them can be written as
generalized Jordan products of the two marginal channels?

The Jordan product gives a sufficient condition for the
coexistence of quantum effects~\cite{r7}. Girard, Pl\'avala, and
Sikora (GPS) generalized this construction to
channels~\cite[Supplementary Note 4, Definition 19]{r8}.
Take a Hermitian auxiliary operator $A$ on three copies
$R,X_1,X_2$ of the common input space. Its marginals on
$RX_1$ and $RX_2$ must both equal the Choi matrix of the
identity channel. We obtain the Choi matrix of the generalized
Jordan product by applying the first channel to $X_1$ and
the second to $X_2$, leaving the reference system $R$
unchanged. For every such $A$, the resulting matrix has
the Choi matrices of the two channels as its marginals.

Can we choose $A$ so that the resulting matrix is positive
semidefinite? If so, we have the Choi matrix of a joint
channel. We call this joint channel \emph{representable}
and $A$ a \emph{lift} of its Choi matrix. Following
GPS~\cite[Supplementary Note 4, Definition 21 and Remark 22]{r8},
we call two channels \emph{generalized Jordan compatible}
if they admit a representable joint channel.

If both marginal channels are invertible as linear maps,
every joint channel is
representable~\cite[Supplementary Note 4, Theorem 24]{r8}.
Indeed, applying the inverses to the respective outputs
of any joint Choi matrix gives a lift.

For channels on a common matrix space, GPS proved that
the generalized Jordan-compatible pairs are dense among
the compatible pairs~\cite[Supplementary Note 5, Theorem 34]{r8}.
They conjectured that every compatible pair on that space
has at least one representable joint
channel~\cite[Supplementary Note 4, p.~20, final paragraph]{r8}.

We show that the conjecture fails already for qubits.
This is the smallest possible dimension for a counterexample.
In dimension one the identity is
the only channel, and the unique joint Choi matrix for
$(\mathrm{id},\mathrm{id})$ has the scalar $1$ as a lift.

Our example consists of two Pauli channels with Bloch
matrices $\operatorname{diag}(a,a,0)$ and
$\operatorname{diag}(a,0,a)$, where $0\leq a\leq1/2$.
Since the first channel annihilates $Z$ and the second
annihilates $Y$, no Pauli string in a generalized Jordan
output can contain $Z$ on the first output or $Y$ on the
second. In particular, the coefficients of
$I_R\otimes Y\otimes Y$ and $I_R\otimes Z\otimes Z$ vanish.
For the maximally mixed input, the $Y\otimes Y$ and
$Z\otimes Z$ correlations therefore vanish for every
representable joint channel. For $a>\sqrt2-1$, however,
a positive semidefinite witness shows that their sum
is strictly negative for every joint channel. At
$a=9/20$ we establish compatibility by constructing a
positive definite joint Choi matrix $C_\star$
(Theorem~\ref{thm:counterexample}).

To determine the full interval of counterexamples in this
family, we obtain analytical solutions to two semidefinite
programs formulated by GPS~\cite[Supplementary Note 6]{r8}.
The ordinary margin is the maximum of the least eigenvalue
over all Hermitian matrices with the prescribed Choi
marginals. Restricting the maximization to generalized
Jordan outputs gives the generalized Jordan margin.
Each form of compatibility holds if and only if the
corresponding margin is nonnegative. The same witness
gives an upper bound on the generalized Jordan margin
that is attained for every $a$
(Proposition~\ref{prop:gj-margin}).
For the ordinary margin, symmetry reduces the optimization
to two real parameters
(Proposition~\ref{prop:ordinary-margin}).
Both margins decrease linearly with $a$. The generalized
Jordan margin vanishes at $a_{\mathrm J}=\sqrt2-1$,
and the ordinary margin at
$a_{\mathrm C}=\sqrt{71-17\sqrt{17}}/2$.
The counterexamples occur exactly for
$a_{\mathrm J}<a\leq a_{\mathrm C}$.

GPS asked whether the validity of their conjecture depends
on the input and output dimensions~\cite[Discussion, p.~5]{r8}.
In arbitrary finite dimensions, we show that a joint Choi
matrix for $\Phi_1$ and $\Phi_2$ has a lift if and only if
it belongs to $\mathcal L(R)\otimes\operatorname{im}\Phi_1
\otimes\operatorname{im}\Phi_2$ (Theorem~\ref{thm:output-image}).
If both marginal channels are surjective, every joint
channel is representable. This extends the result of GPS
for invertible channels. Suppose that each channel image
admits a completely positive, trace-preserving (CPTP)
retraction. Applying these retractions to the respective
outputs of any joint channel preserves both marginals
and yields a representable joint channel
(Proposition~\ref{prop:retraction}).

By the density theorem of GPS, we can approximate our
counterexample by generalized Jordan-compatible pairs.
More generally, suppose that a sequence of such pairs
on fixed finite-dimensional spaces converges to a pair
with no representable joint channel. For each pair in
the sequence, we minimize the trace norm over all lifts
of its joint Choi matrices. We show that this minimum
tends to infinity. Using a separating witness for the
limiting pair~\cite[Supplementary Note 6, Theorem 40]{r8},
we derive an explicit lower bound on the rate of
divergence (Proposition~\ref{prop:lift-divergence}).

In our Pauli example, we fix $a=9/20$ and replace both
zero Bloch multipliers by $\epsilon>0$. For sufficiently
small $\epsilon$, we can choose positive definite joint
Choi matrices converging to $C_\star$ as
$\epsilon\downarrow0$ (Proposition~\ref{prop:nonclosed}).
For $0<\epsilon\leq1$, the perturbed channels are
invertible as linear maps, so the two margins coincide.
The ordinary margin is continuous and positive at
$\epsilon=0$, whereas the generalized Jordan margin
is negative there.

We use the prescribed marginals of the lift to sharpen
the lower bound obtained from the witness. We then
construct a different family of joint Choi matrices
converging to a singular matrix. The trace norms of
their lifts match this lower bound to leading order.
Thus the minimum trace norm is
$(2\sqrt2-22/9)/\epsilon+O(1)$ as $\epsilon\downarrow0$
(Theorem~\ref{thm:sharp-lift}).

\section{Channel images and representability}
\label{sec:images}

We use the Schr\"odinger picture. All Hilbert spaces are
finite dimensional and channels are CPTP linear maps.
Let $R$ be a copy of the input space $X$. With respect
to corresponding orthonormal bases of $R$ and $X$ we
define the Choi matrix of a linear map
$\Phi:\mathcal L(X)\to\mathcal L(Y)$ by~\cite{r17}
\begin{equation}
\begin{gathered}
J(\Phi)=\sum_{i,j}|i\rangle\langle j|_R\otimes
\Phi(|i\rangle\langle j|_X),\\
J(\mathrm{id})=|\Omega\rangle\langle\Omega|,
\qquad
|\Omega\rangle=\sum_i |i\rangle_R\otimes |i\rangle_X.
\end{gathered}
\label{eq:1}
\end{equation}
Here $|\Omega\rangle$ is unnormalized, so that
$\operatorname{Tr}J(\Phi)=d_X$, the dimension of $X$, for
every trace-preserving $\Phi$. Taking the partial transpose
on $R$ in Eq.~\eqref{eq:1} gives the correspondence
of Jamio\l{}kowski~\cite{r18}.

Let $\Phi_j:\mathcal L(X)\to\mathcal L(Y_j)$, $j=1,2$,
be two channels. A positive semidefinite operator $C$ on
$RY_1Y_2$ is the Choi matrix of a joint channel for
$\Phi_1$ and $\Phi_2$ if and only if
\begin{equation}
\operatorname{Tr}_{Y_2}C=J(\Phi_1),
\qquad \operatorname{Tr}_{Y_1}C=J(\Phi_2).
\label{eq:2}
\end{equation}
Indeed, either marginal condition implies the
normalization $\operatorname{Tr}_{Y_1Y_2}C=I_R$.

Let $X_1$ and $X_2$ be two copies of $X$. The auxiliary
operators used by GPS~\cite[Supplementary Note 4,
Definitions 19 and 21]{r8} are the Hermitian solutions
of Eq.~\eqref{eq:2} with both channels taken to be the
identity. They form the set
\begin{equation}
\begin{gathered}
\mathcal{A}=\{A\in\operatorname{Herm}(RX_1X_2):\\
\operatorname{Tr}_{X_2}A=J(\mathrm{id}),\quad
\operatorname{Tr}_{X_1}A=J(\mathrm{id})\}.
\end{gathered}
\label{eq:3}
\end{equation}
Here the two copies of $J(\mathrm{id})$ act on $RX_1$
and $RX_2$, respectively. We define the linear map from
$\mathcal L(RX_1X_2)$ to $\mathcal L(RY_1Y_2)$ by
\[
F_{\Phi_1,\Phi_2}
=\mathrm{id}_R\otimes\Phi_1\otimes\Phi_2.
\]
For $A\in\mathcal A$, the generalized Jordan product
of $\Phi_1$ and $\Phi_2$ with respect to $A$ has Choi
matrix $C=F_{\Phi_1,\Phi_2}(A)$. We call $C$ a
\emph{generalized Jordan output} and $A$ a generalized
Jordan representation, or \emph{lift}, of $C$.

The matrix $C$ has the marginals in Eq.~\eqref{eq:2}.
Since $\Phi_2$ is trace preserving, we have
\[
\begin{aligned}
\operatorname{Tr}_{Y_2}C
&=(\mathrm{id}_R\otimes\Phi_1)
  (\operatorname{Tr}_{X_2}A)\\
&=(\mathrm{id}_R\otimes\Phi_1)J(\mathrm{id})
=J(\Phi_1),
\end{aligned}
\]
and similarly $\operatorname{Tr}_{Y_1}C=J(\Phi_2)$.

A lift of $C$ is \emph{feasible} if $C\succeq0$.
A joint channel is \emph{representable} if its Choi
matrix admits a lift. Two channels are
\emph{generalized Jordan compatible} if they have
a representable joint channel.

For a linear map $F$, we denote its Hilbert--Schmidt
adjoint by $F^*$. For an operator $B$, we use the
trace norm $\|B\|_1=\operatorname{Tr}\sqrt{B^\dagger B}$
and the operator norm $\|B\|_\infty$.

\subsection{The set of representable joint channels}

Let us denote by $\mathcal C(\Phi_1,\Phi_2)$ the set
of all joint Choi matrices and by
$\mathcal C_{\mathrm{GJ}}(\Phi_1,\Phi_2)$ the subset
corresponding to representable joint channels, i.e.,
\[
\begin{aligned}
\mathcal C(\Phi_1,\Phi_2)
&=\{C\succeq0:\operatorname{Tr}_{Y_2}C=J(\Phi_1),\\
&\qquad\operatorname{Tr}_{Y_1}C=J(\Phi_2)\},\\
\mathcal C_{\mathrm{GJ}}(\Phi_1,\Phi_2)
&=\{F_{\Phi_1,\Phi_2}(A):A\in\mathcal A,\\
&\qquad F_{\Phi_1,\Phi_2}(A)\succeq0\}.
\end{aligned}
\]
Let $C\in\mathcal C(\Phi_1,\Phi_2)$. With respect to
the fixed basis of $R$, we can write $C$ as a block
matrix $(C_{k\ell})$. If $A=(A_{k\ell})$ is a lift of
$C$, then $C_{k\ell}=(\Phi_1\otimes\Phi_2)(A_{k\ell})$
for all $k,\ell$. These equations can be solved separately
if each $C_{k\ell}$ belongs to
$\operatorname{im}\Phi_1\otimes\operatorname{im}\Phi_2$.
Can we choose the blocks $A_{k\ell}$ so that $A$ is
Hermitian and satisfies both marginal conditions in
Eq.~\eqref{eq:3}?

\begin{theorem}
\label{thm:output-image}
For any two channels $\Phi_j:\mathcal L(X)\to\mathcal L(Y_j)$,
$j=1,2$, we have
\begin{equation}
\mathcal C_{\mathrm{GJ}}(\Phi_1,\Phi_2)
=\mathcal C(\Phi_1,\Phi_2)\cap
\bigl[\mathcal L(R)\otimes\operatorname{im}\Phi_1
\otimes\operatorname{im}\Phi_2\bigr].
\label{eq:joint-image}
\end{equation}
In fact, for any Hermitian $C$ with the marginals
in Eq.~\eqref{eq:2}, there exists a lift of $C$ if and only if
\begin{equation}
C\in\mathcal{L}(R)\otimes\operatorname{im}\Phi_1
\otimes\operatorname{im}\Phi_2.
\label{eq:17}
\end{equation}
\end{theorem}

\paragraph*{Proof.}
We call the image of $F=\mathrm{id}_R\otimes\Phi_1\otimes\Phi_2$
the \emph{product image}. It coincides with the space in
Eq.~\eqref{eq:17}, so only sufficiency needs to be proved.

Let $C$ be a Hermitian operator in the product image
with the marginals in Eq.~\eqref{eq:2}. Choose any $B$
such that $F(B)=C$. Then $F(B^\dagger)=C^\dagger=C$,
so we can take $B$ Hermitian by replacing it with
$(B+B^\dagger)/2$. To obtain a lift of $C$ it now suffices
to add to $B$ a Hermitian operator in $\ker F$ whose
marginals are
\[
D_1=J(\mathrm{id})-\operatorname{Tr}_{X_2}B,
\qquad
D_2=J(\mathrm{id})-\operatorname{Tr}_{X_1}B.
\]
Since $F(B)=C$ and $\Phi_2$ is trace preserving, we have
\[
(\mathrm{id}_R\otimes\Phi_1)(D_1)
=J(\Phi_1)-\operatorname{Tr}_{Y_2}C=0.
\]
Similarly, $(\mathrm{id}_R\otimes\Phi_2)(D_2)=0$.
Thus each block of $D_j$ belongs to $\ker\Phi_j$.
Since $\Phi_j$ preserves trace, every such block is
traceless, and hence
\[
\operatorname{Tr}_{X_j}D_j=0,\qquad j=1,2.
\]

We can now correct either marginal without affecting
the other. Let $\tau_j$ be a state on $X_j$, $j=1,2$,
and define a Hermitian operator $A$ by
\begin{equation}
A_{k\ell}=B_{k\ell}+(D_1)_{k\ell}\otimes\tau_2
+\tau_1\otimes(D_2)_{k\ell}.
\label{eq:18}
\end{equation}
Since $\operatorname{Tr}\tau_2=1$ and
$\operatorname{Tr}_{X_2}D_2=0$, the $RX_1$ marginal
of $A$ is $\operatorname{Tr}_{X_2}B+D_1=J(\mathrm{id})$.
Similarly, $\operatorname{Tr}_{X_1}A=J(\mathrm{id})$.
Both terms added to $B_{k\ell}$ lie in
$\ker(\Phi_1\otimes\Phi_2)$, so $F(A)=F(B)=C$.
Hence $A$ is a lift of $C$. For $C\succeq0$ this proves
Eq.~\eqref{eq:joint-image}.
\unskip\nobreak\hfill\ensuremath{\blacksquare}\par

If $\Phi_1$ and $\Phi_2$ are surjective,
Eq.~\eqref{eq:joint-image} reduces to
$\mathcal C_{\mathrm{GJ}}=\mathcal C$.
Under this assumption, $\Phi_j$ has a nontrivial kernel
precisely when $\dim Y_j<\dim X$.

For any fixed pair of channels, $\mathcal C_{\mathrm{GJ}}$
is compact even if the set of feasible lifts is unbounded.
Indeed, $\mathcal C$ is closed by definition and bounded
since $\|C\|_1=d_X$ for every $C\in\mathcal C$.
By Eq.~\eqref{eq:joint-image},
$\mathcal C_{\mathrm{GJ}}$ is a closed subset of
$\mathcal C$. Even for qubit channels, however, the set
of pairs admitting a representable joint channel is not
closed (Proposition~\ref{prop:nonclosed}).

\subsection{Existence of a representable joint channel}

Theorem~\ref{thm:output-image} suggests looking for local
postprocessings of a joint channel that preserve both
marginals and map its Choi matrix into the product image.
A channel $P_j$ on $\mathcal L(Y_j)$ preserves the
marginal $\Phi_j$ precisely when it acts as the identity
on $\operatorname{im}\Phi_j$. If, in addition,
$\operatorname{im}P_j=\operatorname{im}\Phi_j$, then
$P_j$ is a CPTP retraction onto this subspace.

\begin{proposition}
\label{prop:retraction}
Let $\Phi_1$ and $\Phi_2$ be compatible. If each image
$\operatorname{im}\Phi_j$ admits a CPTP retraction, then
$\Phi_1$ and $\Phi_2$ are generalized Jordan compatible.
\end{proposition}

\paragraph*{Proof.}
Let $P_j$ be a CPTP retraction onto
$\operatorname{im}\Phi_j$, $j=1,2$.
For any joint channel $\Gamma$, put $C=J(\Gamma)$ and
$C'=J\bigl((P_1\otimes P_2)\circ\Gamma\bigr)\succeq0$.
Since $P_2$ is trace preserving and
$P_1\circ\Phi_1=\Phi_1$, we have
\[
\begin{aligned}
\operatorname{Tr}_{Y_2}C'
&=(\mathrm{id}_R\otimes P_1)(\operatorname{Tr}_{Y_2}C)\\
&=(\mathrm{id}_R\otimes P_1)J(\Phi_1)\\
&=J(\Phi_1),
\end{aligned}
\]
and similarly $\operatorname{Tr}_{Y_1}C'=J(\Phi_2)$. Hence
$(P_1\otimes P_2)\circ\Gamma$ is again a joint channel.
As $C'=(\mathrm{id}_R\otimes P_1\otimes P_2)(C)$ belongs
to the product image, this channel is representable by
Theorem~\ref{thm:output-image}.
\unskip\nobreak\hfill\ensuremath{\blacksquare}\par

For example, if $\operatorname{im}\Phi_j$ is the full
diagonal algebra in some orthonormal basis, we can take
$P_j$ to be the completely dephasing channel in that basis.
If $\operatorname{im}\Phi_j=\operatorname{span}\{\tau\}$
for some state $\tau$, the replacement channel
$P_j(M)=\operatorname{Tr}(M)\tau$ provides the
required retraction.

\section{A qubit counterexample}
\label{sec:counterexample}

\subsection{\label{sec:pauli-family}A family of singular Pauli channels}

Let $X,Y,Z$ be the usual Pauli matrices and $I$ the
identity. We write a qubit state as
$\rho=(I+xX+yY+zZ)/2$~\cite{r19,r20}. For $0\leq a\leq1/2$,
consider the two maps
\begin{equation}
\Phi_a(\rho)=\frac{I+axX+ayY}{2},
\label{eq:4}
\end{equation}
\begin{equation}
\Psi_a(\rho)=\frac{I+axX+azZ}{2}.
\label{eq:5}
\end{equation}

In the representation $\rho\mapsto\sum_P p_P P\rho P$
the corresponding vectors $(p_I,p_X,p_Y,p_Z)$ are
\begin{equation}
\begin{gathered}
\Phi_a:\quad\frac14(1+2a,1,1,1-2a),
\\
\Psi_a:\quad\frac14(1+2a,1,1-2a,1).
\end{gathered}
\label{eq:6}
\end{equation}
These are probability vectors for $0\leq a\leq1/2$.
At $a=0$, both channels have constant output $I/2$.
For $a>0$, they map the Bloch ball onto disks of radius
$a$ in the $xy$ and $xz$ planes, respectively. Both take
$X$ to $aX$, while $\ker\Phi_a=\mathbb C Z$ and
$\ker\Psi_a=\mathbb C Y$.

We abbreviate $X\otimes X\otimes I$ to $\mathrm{XXI}$
and similarly for other Pauli strings. We use the order
$RY_1Y_2$ for joint Choi matrices and $RX_1X_2$ for
auxiliaries. As only $Y$ changes sign under transposition
in the computational basis, Eq.~\eqref{eq:1} gives
\begin{equation}
\begin{gathered}
J(\Phi_a)=\frac{\mathrm{II}+a(\mathrm{XX}-\mathrm{YY})}{2},
\\
J(\Psi_a)=\frac{\mathrm{II}+a(\mathrm{XX}+\mathrm{ZZ})}{2}.
\end{gathered}
\label{eq:7}
\end{equation}

\subsection{A compatible pair with no representable joint channel}

\begin{theorem}
\label{thm:counterexample}
The channels $\Phi_{9/20}$ and $\Psi_{9/20}$ have a
joint channel, but no representable one.
\end{theorem}

\paragraph*{Motivation for the witness.}
A single joint channel suffices to establish
compatibility. For the second assertion, we seek a
constraint on the output correlations that holds for
every joint channel.

Averaging a joint Choi matrix over the symmetries
described in Appendix~\ref{app:B} preserves both
marginals and positivity. After averaging, the
marginals determine the matrix up to a linear
combination of $\mathrm{IXX}$ and
$S=\mathrm{IYY}+\mathrm{IZZ}$. For $a>0$,
\[
\begin{aligned}
\operatorname{im}\Phi_a&=\operatorname{span}\{I,X,Y\},\\
\operatorname{im}\Psi_a&=\operatorname{span}\{I,X,Z\}.
\end{aligned}
\]
Thus $\mathrm{IXX}$ belongs to the product image,
whereas $\mathrm{IYY}$ and $\mathrm{IZZ}$ are both
orthogonal to it in the Hilbert--Schmidt inner product.
By Theorem~\ref{thm:output-image}, any matrix $C$
that admits a lift satisfies $\operatorname{Tr}(CS)=0$.
The product image condition places no restriction on
the coefficient of $\mathrm{IXX}$.

We therefore seek a positive semidefinite witness of
the form $W=W_0-\lambda S$, with $\lambda>0$ and
$\operatorname{Tr}(W_0C)$ determined by the marginals
alone. If this fixed value is negative at $a=9/20$,
then $\operatorname{Tr}(WC)\geq0$ forces
$\operatorname{Tr}(CS)<0$ for every joint Choi matrix
$C$, without any averaging.

\paragraph*{Proof.}
To construct a joint channel, put
\begin{equation}
H=\mathrm{XXI}-\mathrm{YYI}+\mathrm{XIX}+\mathrm{ZIZ}.
\label{eq:8}
\end{equation}
The matrix $(\mathrm{III}+aH)/4$ has the marginals in
Eq.~\eqref{eq:7}. Both $\mathrm{IXX}$ and $S$ have
zero partial trace over either output. For $a=9/20$,
we take
\begin{equation}
C_\star=\frac14\left[\mathrm{III}+aH+\frac25\mathrm{IXX}
-\frac15S\right].
\label{eq:9}
\end{equation}
As $C_\star$ commutes with $\mathrm{ZZZ}$, it splits
into two parity blocks. These are unitarily equivalent
(Appendix~\ref{app:A}) and have eigenvalues
\begin{equation}
\frac{25\pm3\sqrt{67}}{80},\qquad
\frac{15\pm\sqrt{187}}{80}.
\label{eq:10}
\end{equation}
Each eigenvalue has multiplicity two in $C_\star$.
Since $25^2>9\cdot67$ and $15^2>187$, we have
$C_\star\succ0$, which proves compatibility.

The nonzero coefficient of $S$ rules out a lift of
$C_\star$. To show that no joint Choi matrix admits
a lift, consider the witness
(in the sense of GPS~\cite[Supplementary Note 6,
Theorem 40 and Remark 41]{r8})
\begin{equation}
\begin{aligned}
W&=\frac18\left(I_8-\frac{P_0}{2}
+\frac{Q_0}{\sqrt2}\right),\\
P_0&=S+\mathrm{XIX}+\mathrm{XXI},\\
Q_0&=\mathrm{YYI}+\mathrm{ZZI}-\mathrm{YIY}-\mathrm{ZIZ}.
\end{aligned}
\label{eq:11}
\end{equation}
The Pauli multiplication rules give
\begin{equation}
P_0^2=4I_8,\qquad Q_0^2=4I_8-2P_0.
\label{eq:13}
\end{equation}
Thus $Q_0^2/8=(I_8-P_0/2)/2$ is an orthogonal
projection. Since $Q_0$ is Hermitian, its eigenvalues
lie in $\{0,\pm2\sqrt2\}$. It follows that
\[
2W=\frac{Q_0^2+2\sqrt2Q_0}{16}
\]
is the orthogonal projection onto the eigenspace of
$Q_0$ corresponding to $2\sqrt2$. This projection has
rank two since $\operatorname{Tr}W=1$. In particular,
$W\succeq0$.

Let $0\leq a\leq1/2$ and let $C$ be any Hermitian matrix
with the marginals in Eq.~\eqref{eq:7}. Write $W=W_0-S/16$.
Each Pauli string in $W_0$ acts trivially on at least
one output. Thus $\operatorname{Tr}(W_0C)$ depends only
on the marginals of $C$ and is unchanged if we replace
$C$ by $(\mathrm{III}+aH)/4$. By orthogonality of the
Pauli strings, we obtain
\begin{equation}
\operatorname{Tr}(WC)
=\frac{1-(1+\sqrt2)a}{4}-\frac{\operatorname{Tr}(CS)}{16}.
\label{eq:15}
\end{equation}

Write $F=F_{\Phi_a,\Psi_a}$ and take $C=F(A)$ for some
$A\in\mathcal A$. As $\Psi_a^*(Y)=0$ and $\Phi_a^*(Z)=0$,
we have $F^*(S)=0$. Hence
$\operatorname{Tr}[F(A)S]=\operatorname{Tr}[AF^*(S)]=0$
and Eq.~\eqref{eq:15} reads
\begin{equation}
\operatorname{Tr}[WF_{\Phi_a,\Psi_a}(A)]
=\frac{1-(1+\sqrt2)a}{4}.
\label{eq:16}
\end{equation}
At $a=9/20$ this is $(11-9\sqrt2)/80<0$ for all
$A\in\mathcal A$. As $W\succeq0$, no such $F(A)$ is
positive semidefinite. Hence no joint channel is representable.
\unskip\nobreak\hfill\ensuremath{\blacksquare}\par

\paragraph*{Constraint on output correlations.}
Let $\Gamma$ be any joint channel for $\Phi_a$ and $\Psi_a$.
For the maximally mixed input, the output state is
$\omega=\Gamma(I/2)$. Writing $C=J(\Gamma)$, we have
$\operatorname{Tr}_R C=\Gamma(I)=2\omega$. Since
$S=I_R\otimes(Y\otimes Y+Z\otimes Z)$, we obtain
\[
\begin{aligned}
\operatorname{Tr}(CS)
&=\operatorname{Tr}\bigl[\Gamma(I)
(Y\otimes Y+Z\otimes Z)\bigr]\\
&=2\bigl(\langle Y\otimes Y\rangle_\omega
+\langle Z\otimes Z\rangle_\omega\bigr).
\end{aligned}
\]
At $a=9/20$, the joint channel with Choi matrix
$C_\star$ gives $-1/5$ for each correlation.

For any joint Choi matrix $C$, we have
$\operatorname{Tr}(WC)\geq0$ since $W,C\succeq0$.
It follows from Eq.~\eqref{eq:15} that
\[
\langle Y\otimes Y\rangle_\omega
+\langle Z\otimes Z\rangle_\omega
\leq 2\bigl[1-(1+\sqrt2)a\bigr].
\]
For $a>\sqrt2-1$, the sum is therefore strictly
negative for every joint channel. For a representable
joint channel, however, both correlations would vanish
since $\Psi_a^*(Y)=0$ and $\Phi_a^*(Z)=0$.

\subsection{Spectral margins and compatibility thresholds}
\label{sec:margins}

By Eq.~\eqref{eq:16} a representable joint channel can
exist only for $a\leq\sqrt2-1$. We shall see that equality
is possible. The corresponding bound for ordinary
compatibility is strictly larger.

For the pair of channels in Eqs.~\eqref{eq:4} and~\eqref{eq:5}
we define the ordinary margin by
\begin{equation}
\gamma_{\mathrm C}(a)=\max_J\lambda_{\min}(J),
\label{eq:19}
\end{equation}
where $J$ runs over all Hermitian matrices with the
prescribed Choi marginals. Restricting $J$ to the affine
space $F_{\Phi_a,\Psi_a}(\mathcal A)$ gives the
generalized Jordan margin
\begin{equation}
\gamma_{\mathrm J}(a)=\max_{A\in\mathcal A}
\lambda_{\min}\bigl(F_{\Phi_a,\Psi_a}(A)\bigr).
\label{eq:20}
\end{equation}

These are semidefinite programs (SDPs)~\cite{r21} of the
form considered by GPS~\cite[Supplementary Note 6, Eqs.~(123) and (141)]{r8}.
In either affine space the eight eigenvalues of $J$ sum to
two. Hence $\lambda_{\min}(J)\geq t$ implies
$\lambda_{\max}(J)\leq 2-7t$. Thus, in either affine space
the set of $J$ with $\lambda_{\min}(J)\geq t$ is compact.
If we take $t$ to be the least eigenvalue of any one
matrix in the space, the maximum is attained on this
set by continuity.

The channels are therefore compatible if and only if
$\gamma_{\mathrm C}(a)\geq0$. The same equivalence holds
for generalized Jordan compatibility with
$\gamma_{\mathrm J}$ in place of $\gamma_{\mathrm C}$.

\begin{proposition}
\label{prop:gj-margin}
For the channels $\Phi_a$ and $\Psi_a$, $0\leq a\leq1/2$,
we have
\begin{equation}
\gamma_{\mathrm J}(a)=\frac{1-(1+\sqrt2)a}{4}.
\label{eq:21}
\end{equation}
Thus $\Phi_a$ and $\Psi_a$ are generalized Jordan
compatible precisely for $a\leq a_{\mathrm J}:=\sqrt2-1$.
\end{proposition}

\paragraph*{Proof.}
In proving Theorem~\ref{thm:counterexample} we used only
the sign of $\operatorname{Tr}[WF(A)]$, where
$F=F_{\Phi_a,\Psi_a}$. Since $W\succeq0$ and
$\operatorname{Tr}W=1$, we have for all $A\in\mathcal A$
\[
\lambda_{\min}\bigl(F(A)\bigr)
\leq \operatorname{Tr}\bigl[WF(A)\bigr]
=\frac{1-(1+\sqrt2)a}{4},
\]
by Eq.~\eqref{eq:16}. At $a=0$ we have equality since
$F(A)=I_8/4$ for all $A\in\mathcal A$.

Let $a>0$. To find a generalized Jordan output
attaining the bound, consider the two-parameter family
\begin{equation}
J(a,c,d)=\frac14\bigl[\mathrm{III}+aH
+c\mathrm{IXX}+dS\bigr],
\quad c,d\in\mathbb R.
\label{eq:34}
\end{equation}
Each $J(a,c,d)$ has the prescribed marginals.
Its component orthogonal to the product image is
$dS/4$. By Theorem~\ref{thm:output-image}, $J(a,c,d)$
admits a lift if and only if $d=0$.

In the basis of Appendix~\ref{app:A}, the restriction
of $4J(a,c,d)$ to the span of $u_3,u_4$ is
\[
B_-=
\begin{pmatrix}
1-2a+c & -\sqrt{2}\,a\\
-\sqrt{2}\,a & 1-c-2d
\end{pmatrix}.
\]
In the same basis, the restriction of $Q_0$ to this
subspace is $2\sqrt2 X$. Hence the restriction of
$2W$ is $vv^{\mathsf T}$, where
$v=(1,1)^{\mathsf T}/\sqrt2$. The terms containing
$c$ cancel in the Rayleigh quotient, giving
\[
\begin{aligned}
4\lambda_{\min}(J(a,c,d))
&\leq\lambda_{\min}(B_-)\\
&\leq v^{\mathsf T}B_-v\\
&=1-(1+\sqrt2)a-d.
\end{aligned}
\]
For $d=0$, attaining the witness bound requires
equality throughout. In particular, $v$ must be an
eigenvector of $B_-$. Equating the row sums gives
$1-2a+c=1-c$, i.e., $c=a$.

To construct a lift of $J(a,a,0)$, note that $F$ is
diagonal in the Pauli basis and multiplies $\mathrm{IXX}$
by $a^2$. Hence the coefficient of $\mathrm{IXX}$ in
any such lift must be $(a/4)/a^2=1/(4a)$. We define
\begin{equation}
\begin{aligned}
A_{\mathrm b}
&=\frac14\bigl[\mathrm{III}+\mathrm{XXI}-\mathrm{YYI}
+\mathrm{ZZI}+\mathrm{XIX}-\mathrm{YIY}+\mathrm{ZIZ}\bigr],\\
A_a&=A_{\mathrm b}+\frac{1}{4a}\mathrm{IXX}.
\end{aligned}
\label{eq:22}
\end{equation}
Both marginals of $A_{\mathrm b}$ are $J(\mathrm{id})$
and neither is affected by the last term in $A_a$.
Thus $A_a\in\mathcal A$. Since
$F(A_{\mathrm b})=(\mathrm{III}+aH)/4$, we have
$F(A_a)=J(a,a,0)$.

Putting $c=a$ and $d=0$ in Eq.~\eqref{eq:35}, we find
the eigenvalues $1-a\pm\sqrt2a$ of $B_-$ and
$1+a\pm\sqrt6a$ of $B_+$. Each occurs twice in
$4J(a,a,0)$. Since $2+\sqrt2>\sqrt6$, the smaller
eigenvalue of $B_-$ gives
\[
\lambda_{\min}\bigl(F(A_a)\bigr)
=\frac{1-(1+\sqrt2)a}{4}.
\]
Thus $A_a$ attains the bound, proving Eq.~\eqref{eq:21}.
\unskip\nobreak\hfill\ensuremath{\blacksquare}\par

For ordinary compatibility we can also vary $d$. In fact,
if $a>a_{\mathrm J}$, the above Rayleigh quotient can
be nonnegative only for $d<0$, in agreement with the
constraint on the output correlations. The two margins
are compared in Fig.~\ref{fig:margins}. We prove the
following result in Appendix~\ref{app:B}.

\begin{proposition}
\label{prop:ordinary-margin}
The ordinary margin of $\Phi_a$ and $\Psi_a$ is given,
for $0\leq a\leq1/2$, by
\begin{equation}
\gamma_{\mathrm C}(a)=\frac{1-La}{4},
\qquad L=\sqrt{\frac{71+17\sqrt{17}}{32}}.
\label{eq:24}
\end{equation}
Comparing with Proposition~\ref{prop:gj-margin}, we see
that $\Phi_a$ and $\Psi_a$ are compatible but have no
representable joint channel if and only if
\begin{equation}
\begin{gathered}
a_{\mathrm J}<a\leq a_{\mathrm C},\\
a_{\mathrm C}=\frac1L
=\frac{\sqrt{71-17\sqrt{17}}}{2}
\simeq0.476236.
\end{gathered}
\label{eq:25}
\end{equation}
We refer to $(a_{\mathrm J},a_{\mathrm C}]$ as the
\emph{separation interval}.
\end{proposition}

\begin{figure*}[t]
\centering
\includegraphics[width=0.95\linewidth]{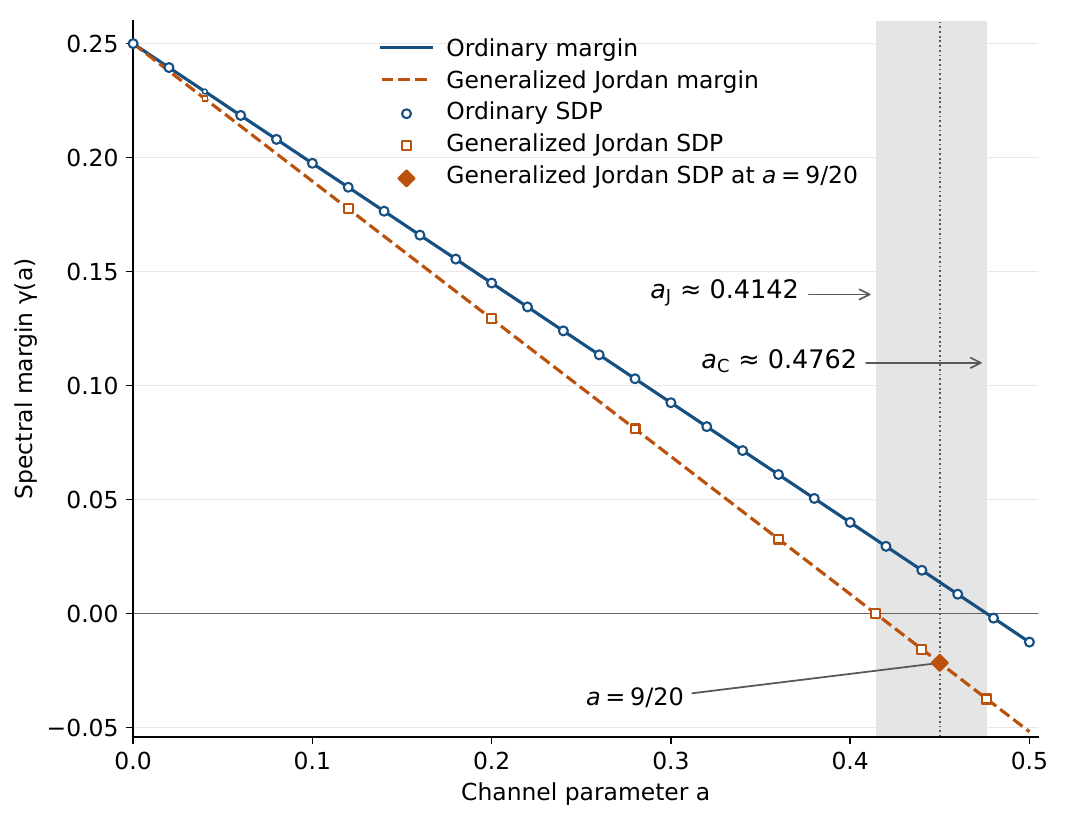}
\caption{\label{fig:margins}
Ordinary (solid line) and generalized Jordan (dashed line)
margins for $\Phi_a$ and $\Psi_a$ [Eqs.~\eqref{eq:24} and~\eqref{eq:21}].
All markers show SDP values obtained without symmetry
reduction. The 26 open circles show the ordinary margin.
The eight open squares and the filled diamond show the
generalized Jordan margin, with the diamond highlighting
$a=9/20$ (Theorem~\ref{thm:counterexample}).
In the shaded interval $a_{\mathrm J}<a\leq a_{\mathrm C}$
the pair is compatible but none of its joint channels
is representable.
OpenAI Codex helped adapt the Python script used to reproduce this figure.}
\end{figure*}

The same family also shows that the retraction condition
in Proposition~\ref{prop:retraction} is not necessary.
For $0<a\leq a_{\mathrm J}$, the channels $\Phi_a$ and
$\Psi_a$ are generalized Jordan compatible by
Proposition~\ref{prop:gj-margin}. Yet
$\operatorname{im}\Phi_a=\operatorname{span}\{I,X,Y\}$
admits no CPTP retraction. Indeed, any such retraction
$P$ would be unital and fix both $X$ and $Y$. These
unitaries would therefore belong to the multiplicative
domain of $P$~\cite[Theorem~3.1]{r42}
(see also~\cite[Theorem~2.1]{r30}). Hence
$P(XY)=P(X)P(Y)=iZ$, contradicting
$\operatorname{im}P=\operatorname{span}\{I,X,Y\}$.


\section{Singular limits and the minimum lift norm}
\label{sec:limits}

Fix $a$ in the separation interval
$(a_{\mathrm J},a_{\mathrm C}]$. Suppose that a sequence
of compatible pairs of invertible channels converges to
$(\Phi_a,\Psi_a)$. Every joint Choi matrix for an
approximating pair has a unique lift, whereas no joint
Choi matrix for the limiting pair admits a lift.
Can we choose a joint channel for each pair in the
sequence so that the resulting lifts remain bounded
in trace norm?

In arbitrary finite dimensions, every joint Choi matrix
$C$ satisfies $\|C\|_1=\operatorname{Tr}C=d_X$.
By Eq.~\eqref{eq:3}, every lift $A$ has the same trace.
Writing $A=A_+-A_-$, where $A_\pm\succeq0$ and
$A_+A_-=0$, we have
\begin{equation}
\|A\|_1=\operatorname{Tr}A_++\operatorname{Tr}A_-
=d_X+2\operatorname{Tr}A_-.
\label{eq:trace-negativity}
\end{equation}
Thus, for a fixed pair of channels, minimizing
$\|A\|_1$ over the feasible lifts is equivalent to
minimizing the negative spectral weight
$\operatorname{Tr}A_-$ of $A$.

\subsection{Divergence of the minimum lift norm}

For each $n$, let $A_n$ be any feasible lift for the
$n$th pair of channels in the sequence above. Then
$\|A_n\|_1\to\infty$. Otherwise, $(A_n)$ would have
a bounded subsequence and hence a limit point
$A\in\mathcal A$. By continuity,
$F_{\Phi_a,\Psi_a}(A)\succeq0$, contradicting
Proposition~\ref{prop:ordinary-margin}.

The same argument applies without assuming invertibility,
provided that each approximating pair admits a feasible
lift. A separating witness for the limiting pair gives
a lower bound on the rate at which the minimum lift norm
diverges.

\begin{proposition}
\label{prop:lift-divergence}
Let $\Phi_t:\mathcal L(X)\to\mathcal L(Y_1)$ and
$\Psi_t:\mathcal L(X)\to\mathcal L(Y_2)$ be channels on
fixed finite-dimensional spaces, with $\Phi_t\to\Phi_0$
and $\Psi_t\to\Psi_0$ as $t\downarrow0$. Write
$F_t=\mathrm{id}_R\otimes\Phi_t\otimes\Psi_t$.
Suppose that for some $t_0>0$ there is a representable
joint channel for $(\Phi_t,\Psi_t)$ whenever $0<t<t_0$,
but none for $(\Phi_0,\Psi_0)$. For $0<t<t_0$ let
\begin{equation}
\kappa(t)=\inf\{\|A\|_1:A\in\mathcal A,\ F_t(A)\succeq0\}.
\label{eq:general-kappa}
\end{equation}
Then the infimum is attained for each such $t$,
and $\kappa(t)\to\infty$ as $t\downarrow0$.

More precisely, there exist $W\succeq0$ with
$\operatorname{Tr}W=1$ and $\delta>0$ such that
\[
\operatorname{Tr}[WF_0(A)]=-\delta
\qquad\text{for all } A\in\mathcal A.
\]
For this witness and all $0<t<t_0$ we have
\begin{equation}
\kappa(t)\geq
\frac{\delta}{\|(F_t^*-F_0^*)(W)\|_\infty}.
\label{eq:general-lift-bound}
\end{equation}
In particular, if
$\|(F_t^*-F_0^*)(W)\|_\infty\leq c_1t^\alpha$
for some $c_1,\alpha>0$ and all sufficiently small $t>0$,
then $\kappa(t)\geq(\delta/c_1)t^{-\alpha}$.
\end{proposition}

\paragraph*{Proof.}
Fix $0<t<t_0$ and choose a feasible lift $B$.
In computing $\kappa(t)$, it suffices to consider
feasible lifts $A$ with $\|A\|_1\leq\|B\|_1$.
These form a nonempty compact set, so the infimum
is attained.

Since $(\Phi_0,\Psi_0)$ admits no representable joint
channel, the dual SDP for generalized Jordan compatibility
has a feasible solution $(W_1,W_2,W)$ with objective
value $-\delta<0$~\cite[Supplementary Note 6, Eq.~(142),
Theorem 40 and Remark 41]{r8}.
Here $W_j\in\operatorname{Herm}(RX_j)$, $j=1,2$,
and $W$ is a density operator on $RY_1Y_2$.
For every $A\in\mathcal A$, the dual constraint
and Eq.~\eqref{eq:3} give
\[
\begin{aligned}
\operatorname{Tr}[WF_0(A)]
&=\operatorname{Tr}[W_1\operatorname{Tr}_{X_2}A]
 +\operatorname{Tr}[W_2\operatorname{Tr}_{X_1}A]\\
&=\sum_{j=1}^2\operatorname{Tr}[W_jJ(\mathrm{id})]
=-\delta.
\end{aligned}
\]

Now let $A$ be any feasible lift for $(\Phi_t,\Psi_t)$.
Since $W,F_t(A)\succeq0$, we have
$\operatorname{Tr}[WF_t(A)]\geq0$. Hence
\[
\begin{aligned}
\delta
&\leq\operatorname{Tr}[W(F_t-F_0)(A)]\\
&=\operatorname{Tr}\bigl[(F_t^*-F_0^*)(W)A\bigr]\\
&\leq\|(F_t^*-F_0^*)(W)\|_\infty\|A\|_1,
\end{aligned}
\]
where we used the duality between the trace and operator
norms. Since $\delta>0$, the operator norm on the
right is nonzero. Dividing by it and taking the
infimum over feasible lifts gives
Eq.~\eqref{eq:general-lift-bound}.

As $\Phi_t\to\Phi_0$ and $\Psi_t\to\Psi_0$, we have
$F_t^*\to F_0^*$. The denominator in
Eq.~\eqref{eq:general-lift-bound} therefore tends to
zero, so $\kappa(t)\to\infty$ as $t\downarrow0$.
\unskip\nobreak\hfill\ensuremath{\blacksquare}\par

If both families of channels are
Lipschitz continuous at $t=0$, the denominator in
Eq.~\eqref{eq:general-lift-bound} is $O(t)$. In this case
$\kappa(t)\geq c/t$ for some $c>0$ and all sufficiently
small $t>0$.

\subsection{Approximating the singular qubit pair by invertible channels}

GPS proved that, for channels on a common matrix space,
the generalized Jordan-compatible pairs are dense among
the compatible pairs~\cite[Supplementary Note 5, Theorem 34]{r8}.
For $(\Phi_a,\Psi_a)$ we replace the two zero Bloch
multipliers by a common $\epsilon>0$. At $a=9/20$ the
strict positivity of $C_\star$ allows us to do this for
sufficiently small $\epsilon$ while keeping the coefficients
of $\mathrm{IXX}$, $\mathrm{IYY}$, and $\mathrm{IZZ}$ fixed.

Denote by $M(\Phi)$ the Bloch matrix of a unital qubit
channel $\Phi$. Fix $0<a\leq1/2$. For $\epsilon\in(0,1]$
we obtain
\begin{equation}
M(\widehat\Phi_\epsilon)=\operatorname{diag}(a,a,\epsilon),
\qquad M(\widehat\Psi_\epsilon)=\operatorname{diag}(a,\epsilon,a).
\label{eq:26}
\end{equation}
The Pauli probabilities for $\widehat\Phi_\epsilon$ are
\[
\frac14(1+2a+\epsilon,1-\epsilon,1-\epsilon,1-2a+\epsilon).
\]
Interchanging the last two entries gives the probabilities
for $\widehat\Psi_\epsilon$. Both vectors have nonnegative
entries summing to one. The maps are thus CPTP and, as
all multipliers are nonzero, invertible as linear maps.
The common value of $\epsilon$ preserves the symmetry under
the combined rotation and output swap of Appendix~\ref{app:B}.
We write $F_\epsilon=F_{\widehat\Phi_\epsilon,\widehat\Psi_\epsilon}$.

\begin{proposition}[Nonclosedness of generalized Jordan compatibility]
\label{prop:nonclosed}
Fix $a=9/20$. For every $0<\epsilon\leq1/100$, the channels
in Eq.~\eqref{eq:26} admit a positive definite joint Choi
matrix $\widehat C_\epsilon$ with a lift $\widehat A_\epsilon$.
These matrices satisfy $\widehat C_\epsilon\to C_\star$ in trace norm
as $\epsilon\downarrow0$. The limiting pair
$(\Phi_{9/20},\Psi_{9/20})$ admits no representable joint
channel (Theorem~\ref{thm:counterexample}). Thus the set
of generalized Jordan-compatible pairs of qubit channels
is not closed.
\end{proposition}

\paragraph*{Proof.}
To obtain the prescribed marginals we add
$\epsilon\,\mathrm{ZZ}/2$ to $J(\Phi_a)$ and
$-\epsilon\,\mathrm{YY}/2$ to $J(\Psi_a)$. It suffices
to change two coefficients of the joint Choi matrix.
Take
\begin{equation}
\widehat C_\epsilon=C_\star+E_\epsilon,\qquad
E_\epsilon=\frac{\epsilon}{4}
\bigl(\mathrm{ZZI}-\mathrm{YIY}\bigr).
\label{eq:27}
\end{equation}
By Eq.~\eqref{eq:10}, the least eigenvalue of $C_\star$
is $m=(25-3\sqrt{67})/80>1/200$.
As $\mathrm{ZZI}$ and $\mathrm{YIY}$ anticommute,
$\|E_\epsilon\|_\infty=\epsilon/(2\sqrt2)\leq\epsilon/2$.
For $0<\epsilon\leq1/100$, Weyl's inequality gives
\[
\lambda_{\min}(\widehat C_\epsilon)\geq m-\epsilon/2>0.
\]

Since both channels are invertible, $\widehat C_\epsilon$
has a unique lift. For $A_{\mathrm b}$ in
Eq.~\eqref{eq:22} we have
\[
F_\epsilon(A_{\mathrm b})
=\frac{\mathrm{III}+aH}{4}+E_\epsilon.
\]
It remains to reproduce the output correlation terms
of $C_\star$. Under $F_\epsilon$ the multiplier of
$\mathrm{IXX}$ is $a^2$, while those of $\mathrm{IYY}$
and $\mathrm{IZZ}$ are both $a\epsilon$. Dividing the
three coefficients in $C_\star$ by their respective
multipliers, we obtain
\begin{equation}
\widehat A_\epsilon=A_{\mathrm b}
+\frac{1}{10a^2}\mathrm{IXX}
-\frac{1}{20a\epsilon}\bigl(\mathrm{IYY}+\mathrm{IZZ}\bigr).
\label{eq:29}
\end{equation}
The added terms have zero partial trace over either
input copy, so $\widehat A_\epsilon\in\mathcal A$.
By construction,
$F_\epsilon(\widehat A_\epsilon)=\widehat C_\epsilon\succ0$.
Equation~\eqref{eq:27} gives
$\widehat C_\epsilon\to C_\star$ in trace norm as
$\epsilon\downarrow0$. The generalized Jordan-compatible
pairs $(\widehat\Phi_\epsilon,\widehat\Psi_\epsilon)$
therefore converge to the counterexample of
Theorem~\ref{thm:counterexample}.
\unskip\nobreak\hfill\ensuremath{\blacksquare}\par

At $a=9/20$, the lift in Eq.~\eqref{eq:29} has trace
norm of order $1/\epsilon$ as $\epsilon\downarrow0$.
Since both channels depend affinely on $\epsilon$,
Proposition~\ref{prop:lift-divergence} gives a lower
bound of the same order for every feasible lift.
Thus varying the output correlations cannot reduce
the order of divergence.

\subsection{Spectral margins and the minimum lift norm}

We keep $a=9/20$ fixed and set
$(\widehat\Phi_0,\widehat\Psi_0)=(\Phi_a,\Psi_a)$.
For $0\leq\epsilon\leq1$, let
$\widehat\gamma_{\mathrm C}(\epsilon)$ and
$\widehat\gamma_{\mathrm J}(\epsilon)$ denote the
ordinary and generalized Jordan margins of
$(\widehat\Phi_\epsilon,\widehat\Psi_\epsilon)$,
respectively.

For $0<\epsilon\leq1$, both channels are invertible
and hence surjective. By Eq.~\eqref{eq:17},
$F_\epsilon(\mathcal A)$ is the entire affine space
of Hermitian matrices with the prescribed Choi
marginals. Maximizing the least eigenvalue over
this space gives both margins. Thus
\[
\widehat\gamma_{\mathrm J}(\epsilon)
=\widehat\gamma_{\mathrm C}(\epsilon),
\qquad 0<\epsilon\leq1.
\]

To determine their common limit as $\epsilon\downarrow0$,
we use the perturbation $E_\epsilon$ in
Eq.~\eqref{eq:27}. The translation
$J\mapsto J+E_\epsilon$ maps the affine space of
Hermitian matrices with the original Choi marginals
onto the corresponding space for the perturbed pair.
By Weyl's inequality, the least eigenvalues of $J$
and $J+E_\epsilon$ differ by at most
$\|E_\epsilon\|_\infty=\epsilon/(2\sqrt2)$.
Since this bound is uniform in $J$, we obtain
\begin{equation}
\left|\widehat\gamma_{\mathrm C}(\epsilon)
-\gamma_{\mathrm C}(9/20)\right|
\leq\frac{\epsilon}{2\sqrt2}.
\label{eq:path-margin-bound}
\end{equation}

Thus the ordinary margin is continuous at $\epsilon=0$,
and both margins tend to $\gamma_{\mathrm C}(9/20)$
as $\epsilon\downarrow0$. At $\epsilon=0$, however,
the product image condition restricts the maximization
for the generalized Jordan margin to a proper affine
subspace. Propositions~\ref{prop:gj-margin}
and~\ref{prop:ordinary-margin} give
\begin{equation}
\begin{aligned}
\lim_{\epsilon\downarrow0}\widehat\gamma_{\mathrm J}(\epsilon)
&=\gamma_{\mathrm C}(9/20)=0.0137727726\ldots>0,\\
\widehat\gamma_{\mathrm J}(0)
&=\gamma_{\mathrm J}(9/20)=\frac{11-9\sqrt2}{80}<0.
\end{aligned}
\label{eq:path-margin-jump}
\end{equation}

By Eq.~\eqref{eq:16}, the witness $W$ satisfies
$\operatorname{Tr}[WF_0(A)]=\widehat\gamma_{\mathrm J}(0)$
for every $A\in\mathcal A$. For the perturbed pair,
we use the two prescribed marginals of $A$ to improve
the lower bound in Proposition~\ref{prop:lift-divergence}.
With this choice of $W$, the resulting bound is sharp
to leading order as $\epsilon\downarrow0$.

\begin{theorem}[Sharp asymptotics of the minimum lift norm]
\label{thm:sharp-lift}
Consider the pair of channels in Eq.~\eqref{eq:26}
with $a=9/20$. For $0<\epsilon\leq1/100$, let
$\kappa(\epsilon)$ denote the minimum of $\|A\|_1$
over all feasible lifts $A$ for this pair
[Eq.~\eqref{eq:general-kappa}]. Then
\begin{equation}
\kappa(\epsilon)=\frac{2\sqrt2-22/9}{\epsilon}+O(1)
\qquad(\epsilon\downarrow0).
\label{eq:sharp-asymptotic}
\end{equation}
In particular,
$\lim_{\epsilon\downarrow0}\epsilon\kappa(\epsilon)
=-8\widehat\gamma_{\mathrm J}(0)/a$.
\end{theorem}

In Appendix~\ref{app:C} we obtain a matching upper
bound by adding $E_\epsilon$ to a singular joint
Choi matrix $C_0$ with $\operatorname{Tr}(WC_0)=0$.
When we add $E_\epsilon$ to $C_\star\succ0$ as in
Proposition~\ref{prop:nonclosed}, the coefficient of
$1/\epsilon$ in $\|\widehat A_\epsilon\|_1$ is larger.

\section{Discussion}

Neither channel image changes at $a_{\mathrm J}$.
For $0<a\leq1/2$, the images of $\Phi_a$ and $\Psi_a$
are $\operatorname{span}\{I,X,Y\}$ and
$\operatorname{span}\{I,X,Z\}$, respectively.
By Theorem~\ref{thm:output-image}, a \emph{given} joint
channel is representable if and only if its Choi matrix
lies in the product image. The channel images alone
do not in general determine whether a representable
joint channel exists.
For $0<a\leq a_{\mathrm C}$, the set of joint Choi
matrices is nonempty, but it intersects the product
image precisely when $a\leq a_{\mathrm J}$
(Propositions~\ref{prop:gj-margin}
and~\ref{prop:ordinary-margin}).

The restriction on the correlations can be seen already
for the maximally mixed input. In the separation interval
every joint channel gives a strictly negative sum of the
$Y\otimes Y$ and $Z\otimes Z$ correlations. For a
representable joint channel each would vanish.

For $a>0$, the images of $\Phi_a$ and $\Psi_a$ are
both three-dimensional, and each contains noncommuting
Pauli operators. Both channels are entanglement
breaking~\cite{r31,r40}.
Indeed, for $0\leq a\leq1/2$, the qubit channels are
convex combinations of measure-and-prepare channels,
\[
\begin{aligned}
\Phi_a&=a\Delta_X+a\Delta_Y+(1-2a)\mathcal D,\\
\Psi_a&=a\Delta_X+a\Delta_Z+(1-2a)\mathcal D,
\end{aligned}
\]
where $\Delta_P$ denotes complete dephasing in the
eigenbasis of $P$ and
$\mathcal D(\rho)=\operatorname{Tr}(\rho)I/2$.

For the perturbed Pauli channels of
Proposition~\ref{prop:nonclosed} at $a=9/20$, each
joint Choi matrix has a unique lift because both
channels are invertible. The trace norm of the lift
depends on the choice of joint channel. Keeping the
correlation terms of $C_\star$ fixed as in
Eq.~\eqref{eq:27} gives the lift $\widehat A_\epsilon$
in Eq.~\eqref{eq:29}. Since
$\|\mathrm{IYY}+\mathrm{IZZ}\|_1=8$, we have
$\|\widehat A_\epsilon\|_1\sim8/(9\epsilon)$.
Optimizing over joint channels reduces the coefficient
of $1/\epsilon$ from $8/9$ to $2\sqrt2-22/9$
(Theorem~\ref{thm:sharp-lift}).

By Eq.~\eqref{eq:trace-negativity}, minimizing $\|A\|_1$
over feasible lifts amounts to minimizing the negative
spectral weight $\operatorname{Tr}A_-$ of the lift itself.
Jordan negativity~\cite{r26,r27} is twice the negative
spectral weight of the Choi matrix of the standard
Jordan product. It can be positive even when the
channels are generalized Jordan compatible
(Appendix~\ref{app:D}).

For the perturbed Pauli pair, every lift has trace
two, so Theorem~\ref{thm:sharp-lift} gives
\[
\begin{aligned}
\min_{\substack{A\in\mathcal A\\F_\epsilon(A)\succeq0}}
\operatorname{Tr}A_-
&=\frac{\kappa(\epsilon)-2}{2}\\
&=\frac{2\sqrt2-22/9}{2\epsilon}+O(1)
\end{aligned}
\]
as $\epsilon\downarrow0$. The positive definite joint
Choi matrices $\widehat C_\epsilon$ converge in trace
norm to $C_\star\succ0$. Yet whichever joint channel
we choose for each $\epsilon$, the negative spectral
weight of the resulting lift tends to infinity.

\paragraph*{Numerical checks.}
For Fig.~\ref{fig:margins}, we formulated the full SDPs in
Eqs.~\eqref{eq:19} and~\eqref{eq:20} using
CVXPY~1.9.3~\cite{swcvxpy} and solved them with
Clarabel~0.11.1~\cite{swclarabel}.
The solver settings, including the nondefault value of the
static regularization constant, are documented in
Ref.~\cite{figdata}.
OpenAI Codex assisted with the SDP implementation and the
verification scripts.

\section*{Data availability}

The code, numerical data, and solver residuals for
Fig.~\ref{fig:margins} have been deposited on
Zenodo~\cite{figdata} (DOI
\href{https://doi.org/10.5281/zenodo.25406796}%
{\nobreak 10.5281/zenodo.25406796}).
The files are currently available from the authors upon
reasonable request and will be made publicly available
on Zenodo upon journal publication.

\begin{samepage}
\textit{AI statement.---}OpenAI Codex assisted in
developing and checking steps in the proofs, interpreting
the output correlations, comparing our results with
prior work, writing code for numerical checks and
plotting, and drafting and revising the manuscript.
The checks included symbolic calculations of Choi
marginals, spectra, and witness identities and comparisons
of the analytical margins with the archived SDP solutions.
The authors decided which questions to examine and
which revisions to adopt. They take full responsibility
for the content of this article.\par
\end{samepage}

\textbf{\textit{Note added.}}---While preparing this
manuscript, we learned that the TrureTuring
project~\cite{r29} had independently constructed a
four-dimensional counterexample to the generalized
Jordan compatibility conjecture. By then, we had
already obtained the results reported here.
The two measure-and-prepare channels in that construction
share a three-dimensional image consisting of diagonal
matrices. That work leaves the minimum dimension open.
Our qubit example attains the minimum dimension of two.
For our family of Pauli channels, we determine the exact
interval of $a$ for which the channels are compatible
but not generalized Jordan compatible.

\appendix

\section{Positive definiteness of the joint Choi matrix
\texorpdfstring{$C_\star$}{C*}}
\label{app:A}

In the usual ordering $\lvert000\rangle,\lvert001\rangle,
\ldots,\lvert111\rangle$ of the computational basis,
Eq.~\eqref{eq:9} reads
\begin{equation}
C_\star=\frac{1}{80}
\begin{pmatrix}
25&0&0&12&0&9&18&0\\
0&15&4&0&9&0&0&18\\
0&4&33&0&0&0&0&9\\
12&0&0&7&0&0&9&0\\
0&9&0&0&7&0&0&12\\
9&0&0&0&0&33&4&0\\
18&0&0&9&0&4&15&0\\
0&18&9&0&12&0&0&25
\end{pmatrix}.
\label{eq:30}
\end{equation}
The operators $H$, $S=\mathrm{IYY}+\mathrm{IZZ}$, and
$\mathrm{IXX}$ commute with $\mathrm{ZZZ}$ and $\mathrm{XXX}$.
In the ordering of Eq.~\eqref{eq:30}, $\mathrm{XXX}$ maps
the even-parity basis vectors indexed by $1,4,6,7$ to
those indexed by $8,5,3,2$, respectively. Thus each
of the three operators has identical parity blocks in
these bases.

Since $S^2=2(I_8-\mathrm{IXX})$, any eigenbasis of $S$
also diagonalizes $\mathrm{IXX}$. In the even-parity
subspace, choose normalized eigenvectors $u_2$ and $u_4$
of $S$ with eigenvalues $2$ and $-2$, respectively.
Then $u_1=Hu_2/\sqrt2$ and $u_3=-Hu_4/\sqrt2$ form
an orthonormal basis of the kernel of $S$ in this
subspace. Explicitly, we take
\begin{equation}
\begin{aligned}
u_1&=\frac{\lvert000\rangle+\lvert011\rangle+
\lvert101\rangle+\lvert110\rangle}{2},
&u_2&=\frac{\lvert000\rangle-\lvert011\rangle}{\sqrt{2}},\\
u_3&=\frac{\lvert000\rangle+\lvert011\rangle-
\lvert101\rangle-\lvert110\rangle}{2},
&u_4&=\frac{\lvert101\rangle-\lvert110\rangle}{\sqrt{2}}.
\end{aligned}
\label{eq:31}
\end{equation}
We have $Hu_1=2u_1+\sqrt2u_2$ and $Hu_3=-2u_3-\sqrt2u_4$.
Thus $\operatorname{span}\{u_1,u_2\}$ and
$\operatorname{span}\{u_3,u_4\}$ are invariant under
$H$, $S$, and $\mathrm{IXX}$.
With the unitary matrix
\[
U=\bigl[u_1,\ldots,u_4,\mathrm{XXX}u_1,\ldots,
\mathrm{XXX}u_4\bigr]
\]
we obtain
\begin{equation}
\begin{gathered}
80U^\dagger C_\star U=B_1\oplus B_2\oplus B_1\oplus B_2,\\
B_1=\begin{pmatrix}46&9\sqrt{2}\\9\sqrt{2}&4\end{pmatrix},
\qquad
B_2=\begin{pmatrix}10&-9\sqrt{2}\\-9\sqrt{2}&20\end{pmatrix}.
\end{gathered}
\label{eq:32}
\end{equation}
The eigenvalues of $B_1$ and $B_2$ are $25\pm3\sqrt{67}$
and $15\pm\sqrt{187}$, respectively. Dividing by $80$
gives the eigenvalues in Eq.~\eqref{eq:10}, each with
multiplicity two. Hence $C_\star\succ0$.

\section{Ordinary compatibility threshold and spectral margin}
\label{app:B}

\paragraph*{Proof of Proposition~\ref{prop:ordinary-margin}.}
For fixed $a$, $\gamma_{\mathrm C}(a)$ is the largest
$t$ for which there is a Hermitian matrix $J\succeq tI_8$
with the marginals in Eq.~\eqref{eq:7}. Given such a $J$,
let $\widetilde J$ be the average of the four matrices
$P^{\otimes3}JP^{\otimes3}$, $P=I,X,Y,Z$, and their
complex conjugates. All eight matrices have the same
spectrum as $J$, so $\widetilde J\succeq tI_8$.
Averaging preserves the two marginals since they are
real and commute with $P\otimes P$ for each $P$.

Let $n_P$ count the occurrences of $P$ in a Pauli
string with nonzero coefficient in $\widetilde J$.
Since $\widetilde J$ is real and Hermitian, $n_Y$ is
even. Invariance under conjugation by $\mathrm{XXX}$
and $\mathrm{ZZZ}$ requires $n_Y+n_Z$ and $n_X+n_Y$,
respectively, to be even. Thus $n_X,n_Y,n_Z$ are all
even. The only such strings acting nontrivially on both
outputs are $\mathrm{IXX}$, $\mathrm{IYY}$, and
$\mathrm{IZZ}$. The marginals fix the coefficients of
all other surviving strings. With $H$ as in
Eq.~\eqref{eq:8}, we obtain
\[
\widetilde J(a,c_x,c_y,c_z)
=\frac14\bigl[\mathrm{III}+aH+c_x\mathrm{IXX}
+c_y\mathrm{IYY}+c_z\mathrm{IZZ}\bigr].
\]

A rotation by $\pi/2$ about the $x$ axis interchanges
the two Bloch disks of Sec.~\ref{sec:pauli-family}.
We combine this rotation with a swap of the outputs.
Put $U=(I-iX)/\sqrt2$ and
\[
V=\operatorname{SWAP}_{Y_1Y_2}
(\overline U\otimes U\otimes U),
\]
where the bar denotes complex conjugation in the
computational basis. Conjugation by $U$ takes
$(X,Y,Z)$ to $(X,Z,-Y)$, while conjugation by
$\overline U$ takes it to $(X,-Z,Y)$. Hence conjugation
by $V$ interchanges the two summands
$\mathrm{XXI}-\mathrm{YYI}$ and $\mathrm{XIX}+\mathrm{ZIZ}$
of $H$. Its only effect on $\widetilde J$ is to
exchange $c_y$ and $c_z$, so
\[
\frac12\bigl(\widetilde J+V\widetilde JV^\dagger\bigr)
=J\!\left(a,c_x,\frac{c_y+c_z}{2}\right).
\]
This average still has the prescribed marginals and
is bounded below by $tI_8$. In maximizing $t$, we may
therefore restrict ourselves to the family $J(a,c,d)$
of Eq.~\eqref{eq:34}.

In the basis of Appendix~\ref{app:A}, each parity block
of $4J(a,c,d)$ has the form $B_+\oplus B_-$, where
\begin{equation}
B_\pm=
\begin{pmatrix}
1\pm2a+c & \pm\sqrt{2}a\\
\pm\sqrt{2}a & 1-c\pm2d
\end{pmatrix}.
\label{eq:35}
\end{equation}

We first set $t=0$ and ask for which $a$ there exist
$c,d\in\mathbb R$ such that both blocks are positive
semidefinite. We allow all $a\geq0$ in this matrix problem so that
we can later apply the resulting criterion to the
rescaled parameter $a/(1-4t)$ for any $t<1/4$
[Eq.~\eqref{eq:39}].

Suppose $a>0$. Since the off-diagonal entries are nonzero,
positive semidefiniteness requires strictly positive
diagonal entries. Thus $1+c-2a>0$ and $1-c>2|d|$,
so $2a-1<c<1$. For $c$ in this range, taking the
Schur complement of the upper left entry in each block
shows that both blocks are positive semidefinite if
and only if
\begin{equation}
\frac{a^2}{1+c+2a}-\frac{1-c}{2}
\leq d\leq
\frac{1-c}{2}-\frac{a^2}{1+c-2a}.
\label{eq:36}
\end{equation}
We can choose $d$ in this interval if and only if
\begin{equation}
a^2\leq f(c):=\frac{(1-c)(1+c)^2}{2(3-c)}.
\label{eq:37}
\end{equation}
The restriction $c>2a-1$ is now redundant. Indeed,
$f(c)<(1+c)^2/4$ on $(-1,1)$, so $a^2\leq f(c)$ already
implies $1+c>2a$. We can thus maximize $f$ on the fixed
interval $(-1,1)$. Its derivative is
\[
f'(c)=\frac{(c+1)(c^2-5c+2)}{(c-3)^2}.
\]
The only zero in $(-1,1)$ is $c_\ast=(5-\sqrt{17})/2$,
where the sign changes from positive to negative. The
maximum of $f$ is attained at $c_\ast$, giving the ordinary
compatibility threshold
\begin{equation}
a_{\mathrm C}=\sqrt{f(c_\ast)}
=\frac{\sqrt{71-17\sqrt{17}}}{2}
\simeq0.476236.
\label{eq:38}
\end{equation}
In fact the same $c=c_\ast$ works for every
$0<a\leq a_{\mathrm C}$, with any $d$ satisfying
Eq.~\eqref{eq:36}. For $a>a_{\mathrm C}$ no $c$ in
$(-1,1)$ satisfies Eq.~\eqref{eq:37}. At $a=0$ we can
take $J(0,0,0)=I_8/4$. Thus there are $c,d\in\mathbb R$
with $J(a,c,d)\succeq0$ precisely for $0\leq a\leq a_{\mathrm C}$.

To find the ordinary margin, we now require $J\succeq tI_8$.
Since $\operatorname{Tr}J=2$, we have
$\lambda_{\min}(J)\leq1/4$, with equality only for
$J=I_8/4$. This matrix has the prescribed marginals only
at $a=0$, where it gives $\gamma_{\mathrm C}(0)=1/4$.

For $a>0$ we thus have $t<1/4$. By the averaging argument
we can take $J=J(a,c,d)$. Writing $k=1-4t>0$, we find
\begin{equation}
J(a,c,d)-tI_8=kJ\left(\frac ak,\frac ck,\frac dk\right).
\label{eq:39}
\end{equation}
For fixed $k>0$, the parameters $c/k$ and $d/k$ still
range independently over $\mathbb R$. We can therefore
attain $J\succeq tI_8$ if and only if $a/k\leq a_{\mathrm C}$,
or equivalently $t\leq(1-a/a_{\mathrm C})/4$. Taking the
largest such $t$ gives
\begin{equation}
\begin{gathered}
\gamma_{\mathrm C}(a)=\frac{1-a/a_{\mathrm C}}4
=\frac{1-La}4,\\
L=\frac1{a_{\mathrm C}}
=\sqrt{\frac{71+17\sqrt{17}}{32}}.
\end{gathered}
\label{eq:40}
\end{equation}

The same rescaling gives an explicit optimizer.
At $a=a_{\mathrm C}$ and $c=c_\ast$, the interval
in Eq.~\eqref{eq:36} reduces to the single point
$d_\ast=a_{\mathrm C}(1-\sqrt{17})/8$.
For $0\leq a\leq1/2$, set
$k=1-4\gamma_{\mathrm C}(a)=a/a_{\mathrm C}$.
The matrix $J_a=J(a,kc_\ast,kd_\ast)$ has the
prescribed marginals and satisfies
\begin{equation}
J_a-\gamma_{\mathrm C}(a)I_8
=kJ(a_{\mathrm C},c_\ast,d_\ast)\succeq0.
\label{eq:41}
\end{equation}
Thus $J_a$ attains the maximum in Eq.~\eqref{eq:19}.

Comparing Eq.~\eqref{eq:40} with Proposition~\ref{prop:gj-margin},
we have $\gamma_{\mathrm J}(a)<0\leq\gamma_{\mathrm C}(a)$
if and only if $a_{\mathrm J}<a\leq a_{\mathrm C}$.
\unskip\nobreak\hfill\ensuremath{\blacksquare}\par

\paragraph*{Relation to Haapasalo's criterion.}
Substituting the probabilities in Eq.~\eqref{eq:6} into
Haapasalo's criterion~\cite[Sec.~5.2, Eq.~(5.13)]{r16},
we find that for $0\leq a\leq1/2$, $\Phi_a$ and $\Psi_a$
are compatible if and only if $M(a,x,y,z)\succeq0$
for some $x,y,z\in\mathbb R$, where
\begin{equation}
M=
\begin{pmatrix}
(1+2a)/4 & x & y & a/2-z\\
x & 1/4 & z & -y\\
y & z & 1/4 & a/2-x\\
a/2-z & -y & a/2-x & (1-2a)/4
\end{pmatrix}.
\label{eq:43}
\end{equation}

We recover $M$ from the first average $\widetilde J$,
before setting $c_y=c_z$. To diagonalize the terms
$\mathrm{XIX}$ and $\mathrm{ZIZ}$ in $H$, we use the
computational basis on $Y_1$ and the Bell basis on $RY_2$.
Let $e_1,\ldots,e_4$ denote $|000\rangle$, $|011\rangle$,
$|101\rangle$, and $|110\rangle$, respectively.
In the ordered orthonormal basis
\[
\frac1{\sqrt2}\bigl(e_1+e_3,e_2+e_4,e_1-e_3,e_4-e_2\bigr),
\]
the even-parity block of $\widetilde J$ is $M$ with
\begin{equation}
(x,y,z)=\frac14(a+c_x,c_z,a-c_y).
\label{eq:44}
\end{equation}
Since $\widetilde J$ commutes with $\mathrm{ZZZ}$ and
$\mathrm{XXX}$, applying $\mathrm{XXX}$ to this basis
gives the same block for odd parity. Thus $\widetilde J$
is orthogonally similar to $M\oplus M$.

For fixed $a$, the change of variables in Eq.~\eqref{eq:44}
is bijective. The first averaging step cannot decrease
the least eigenvalue, and every
$\widetilde J(a,c_x,c_y,c_z)$ has the prescribed
marginals. Hence Eq.~\eqref{eq:19} gives
\[
\gamma_{\mathrm C}(a)
=\max_{x,y,z\in\mathbb R}\lambda_{\min}(M(a,x,y,z)).
\]

\section{Sharp asymptotics of the minimum lift norm}
\label{app:C}

\paragraph*{Proof of Theorem~\ref{thm:sharp-lift}.}
Let $a=9/20$ and $0<\epsilon\leq1/100$.
Proposition~\ref{prop:nonclosed} ensures feasibility,
and the compactness argument in the proof of
Proposition~\ref{prop:lift-divergence} shows that the
minimum is attained. Set
\begin{equation}
\delta=-\widehat\gamma_{\mathrm J}(0)
=\frac{a(1+\sqrt2)-1}{4}>0.
\label{eq:46}
\end{equation}
For any feasible lift $A$, the auxiliary marginals give
$\operatorname{Tr}(A\mathrm{ZZI})=2$ and
$\operatorname{Tr}(A\mathrm{YIY})=-2$.
Since $F_\epsilon^*(S)=a\epsilon S$ for
$S=\mathrm{IYY}+\mathrm{IZZ}$,
Eqs.~\eqref{eq:11} and~\eqref{eq:16} yield
\begin{equation}
0\leq\operatorname{Tr}[WF_\epsilon(A)]
=-\delta+\frac{\sqrt2\epsilon}{4}
-\frac{a\epsilon}{16}\operatorname{Tr}(AS).
\label{eq:47}
\end{equation}
From $S^2=2(I_8-\mathrm{IXX})$ we obtain
$\|S\|_\infty=2$ and $\|S\|_1=8$.
By duality, $-\operatorname{Tr}(AS)\leq2\|A\|_1$,
so Eq.~\eqref{eq:47} gives
\[
\frac{a\epsilon}{8}\|A\|_1
\geq\delta-\frac{\sqrt2\epsilon}{4}
+\operatorname{Tr}[WF_\epsilon(A)].
\]
Dropping the nonnegative last term and minimizing
over feasible lifts, we obtain
\begin{equation}
\kappa(\epsilon)\geq
\frac{8\delta}{a\epsilon}-\frac{2\sqrt2}{a}.
\label{eq:48}
\end{equation}

To match this bound to leading order, we seek a joint
Choi matrix $C_0$ for the limiting pair with
$\operatorname{Tr}(WC_0)=0$. With $v=(1,1)^{\mathsf T}/\sqrt2$ as in
the proof of Proposition~\ref{prop:gj-margin},
Eqs.~\eqref{eq:15} and~\eqref{eq:35} give
\[
4\operatorname{Tr}[WJ(a,c,d)]
=v^{\mathsf T}B_-v=-4\delta-d.
\]
We therefore take $d_0=-4\delta$. For $d=d_0$,
$B_-\succeq0$ implies $B_-v=0$. The first row gives
$c_0=(2+\sqrt2)a-1$. With $J$ as in Eq.~\eqref{eq:34}, set
\begin{equation}
C_0=J(a,c_0,d_0),\qquad
\widetilde C_\epsilon=C_0+E_\epsilon.
\label{eq:sharp-joint}
\end{equation}
Adding $E_\epsilon$ gives the required Choi marginals.

For $j=1,3$, Eqs.~\eqref{eq:27} and~\eqref{eq:31} give
\[
4E_\epsilon u_j=\sqrt2\,\epsilon u_{j+1},\qquad
4E_\epsilon u_{j+1}=\sqrt2\,\epsilon u_j.
\]
Since $E_\epsilon$ commutes with $\mathrm{XXX}$, the
blocks of $4\widetilde C_\epsilon$ in each parity sector
are $B_\pm+\sqrt2\,\epsilon X$.

Here $B_-=\sqrt2a(I_2-X)$ and $Xv=v$, so the eigenvalue
corresponding to $v$ shifts from zero to $\sqrt2\,\epsilon$.
The other eigenvalue is $\sqrt2(2a-\epsilon)$.
The upper left entry of the perturbed $B_+$ block
is $(4+\sqrt2)a>0$, and
\[
\det(B_++\sqrt2\,\epsilon X)
=\frac{117-72\sqrt2}{50}-4a\epsilon-2\epsilon^2>0,
\]
where we used $\sqrt2<3/2$ and $4a+2\epsilon<2$.
It follows that $C_0$ is singular and positive semidefinite,
while $\widetilde C_\epsilon\succ0$ for $0<\epsilon\leq1/100$.

With $A_{\mathrm b}$ as in Eq.~\eqref{eq:22}, the Pauli
multipliers in the proof of Proposition~\ref{prop:nonclosed} give the lift
\begin{equation}
\widetilde A_\epsilon=A_{\mathrm b}
+\frac{c_0}{4a^2}\mathrm{IXX}
+\frac{d_0}{4a\epsilon}S.
\label{eq:sharp-lift}
\end{equation}
The added terms have zero partial trace over either
input copy, so $\widetilde A_\epsilon\in\mathcal A$.
By construction,
$F_\epsilon(\widetilde A_\epsilon)=\widetilde C_\epsilon$.
Since the first two terms in Eq.~\eqref{eq:sharp-lift}
are independent of $\epsilon$, the reverse triangle
inequality gives
\[
\kappa(\epsilon)\leq\|\widetilde A_\epsilon\|_1
=\frac{|d_0|}{4a\epsilon}\|S\|_1+O(1)
=\frac{8\delta}{a\epsilon}+O(1).
\]
This matches the lower bound in Eq.~\eqref{eq:48} to
leading order. Since $8\delta/a=2\sqrt2-22/9$,
Eq.~\eqref{eq:sharp-asymptotic} follows.
\unskip\nobreak\hfill\ensuremath{\blacksquare}\par

\section{Jordan negativity and generalized Jordan compatibility}
\label{app:D}

Let $E_j$ act as $J(\mathrm{id})$ on $RX_j$ and as
the identity on the other input copy, $j=1,2$.
The standard Jordan product is obtained by taking
$A_{\mathrm{fix}}=(E_1E_2+E_2E_1)/2\in\mathcal A$%
~\cite[Supplementary Note~4, Eqs.~(89)--(92)]{r8}.
The Choi matrix of this product,
$C_{\mathrm{fix}}=F_{\Phi_1,\Phi_2}(A_{\mathrm{fix}})$,
has trace $d_X$. The Jordan negativity
is then~\cite[Eqs.~(14) and~(15)]{r26}
\[
\mathcal I=\|C_{\mathrm{fix}}\|_1-d_X
=2\operatorname{Tr}\bigl[(C_{\mathrm{fix}})_-\bigr].
\]
Thus $\mathcal I=0$ precisely when $C_{\mathrm{fix}}\succeq0$.
Jordan compatibility in the sense of Refs.~\cite{r26,r27}
means that the fixed auxiliary operator $A_{\mathrm{fix}}$
is feasible. Generalized Jordan compatibility requires
only that \emph{some} $A\in\mathcal A$ be feasible.

The optimal universal $1\to2$ qubit cloner~\cite{r41,r28}
illustrates the distinction. Its two marginals are the same
depolarizing channel with Bloch multiplier $2/3$.
Since they are invertible as linear maps, the
cloner is representable by Theorem~\ref{thm:output-image}.
The corresponding noise parameters are $p=q=1/3$,
so Proposition~5(1) of Ref.~\cite{r26} gives $\mathcal I=1/3$.

%

\end{document}